\documentclass[conference]{IEEEtran}

\usepackage{cite}
\usepackage{amsmath,amssymb,amsfonts}
\usepackage{graphicx}
\usepackage{booktabs}
\usepackage{multirow}
\usepackage{array}
\usepackage{textcomp}
\usepackage[table]{xcolor}
\usepackage[hidelinks]{hyperref}  % clickable cross-references and citations
\usepackage{orcidlink} % ORCID icon in the author block
\usepackage{marvosym} % \Letter (corresponding author)

\newcommand{\softmax}{\mathrm{softmax}}
\newcommand{\hl}[1]{\cellcolor{gray!12}#1}

\let\hl\relax
\usepackage{soul}
\let\hl\roamTableHighlight
\sethlcolor{yellow}
\DeclareRobustCommand{\rev}[1]{#1} % camera-ready: highlights off (was \texthl{#1})
\soulregister\cite7
\soulregister\ref7

\let\roamOriginalBibitem\bibitem
\def\roamNewReference{brody2022attentive}
\renewcommand{\bibitem}[1]{%
  \def\roamCurrentReference{#1}%
  \ifx\roamCurrentReference\roamNewReference
    \expandafter\roamHighlightBibitem
  \else
    \expandafter\roamOriginalBibitem
  \fi{#1}}
\long\def\roamHighlightBibitem#1#2\par{%
  \roamOriginalBibitem{#1}\rev{#2}\par}

\makeatletter
\g@addto@macro\normalsize{%
  \setlength\abovedisplayskip{4pt}\setlength\belowdisplayskip{4pt}%
  \setlength\abovedisplayshortskip{2pt}\setlength\belowdisplayshortskip{2pt}}
\makeatother

\usepackage{eso-pic}
\AddToShipoutPictureBG*{\AtPageLowerLeft{\put(\LenToUnit{0.5\paperwidth},\LenToUnit{8mm}){\makebox[0pt][c]{\parbox{0.88\paperwidth}{\centering\scriptsize
\copyright~2026 IEEE. Personal use of this material is permitted. Permission from IEEE must be obtained for all other uses, in any current or future media, including reprinting/republishing this material for advertising or promotional purposes, creating new collective works, for resale or redistribution to servers or lists, or reuse of any copyrighted component of this work in other works. Accepted for publication in the 2026 IEEE International Conference on Bioinformatics and Biomedicine (BIBM).}}}}}
\begin{document}
\bstctlcite{ROAMBSTcontrol}

\title{Region-Graph Optimal Transport Routing for Mixture-of-Experts Whole-Slide Image Classification}

\author{%
\IEEEauthorblockN{Xin Tian\textsuperscript{1}\,\orcidlink{0000-0003-1168-5298}\,\textsuperscript{\Letter},
Jiuliu Lu\textsuperscript{2},
Ephraim Tsalik\textsuperscript{3},
Bart Wanders\textsuperscript{2},
Colleen Knoth\textsuperscript{3},
Julian Knight\textsuperscript{1}}
\IEEEauthorblockA{\textsuperscript{1}Centre for Human Genetics, University of Oxford, Oxford, UK\quad
\textsuperscript{2}Beckman Coulter Diagnostics, Brea, CA, USA\\
\textsuperscript{3}Danaher Corporation, Washington, DC, USA\quad
Email: \{xin.tian, julian.knight\}@well.ox.ac.uk}}

\maketitle

\begin{abstract}
Multiple Instance Learning (MIL) is the standard framework for gigapixel whole-slide image (WSI) classification in computational pathology. However, many MIL aggregators compress heterogeneous tissue regions through shared or globally parameterised pathways, limiting their ability to separate distinct diagnostic evidence within a slide. Mixture-of-Experts (MoE) models offer a natural way to specialise across heterogeneous regions, but conventional softmax routing can lead to imbalanced expert use and spatially fragmented assignments. We propose ROAM (Region-graph OptimAl-transport Mixture-of-experts), a spatially aware MoE-MIL aggregator that routes region tokens to attention-pooling experts through capacity-constrained entropic optimal transport. ROAM first compresses dense patch bags into local region tokens, so routing is performed over tissue neighbourhoods rather than isolated patches. It then uses Sinkhorn optimal transport with explicit expert-capacity marginals to assign region mass to experts and reduce reliance on a few dominant ones. Graph regularisation is applied during the Sinkhorn iterations to reduce fragmented assignments among neighbouring regions. Across four WSI benchmarks, 17 baselines, and two frozen pathology foundation-model encoders, ROAM ranks best or tied-best in 7 of 10 encoder--task settings. Interpretability analysis suggests that ROAM experts develop routing preferences for tumour, stroma, and normal tissue without tissue-level supervision. The code is available at \url{https://github.com/xintian-99/ROAM}.
\end{abstract}

\begin{IEEEkeywords}
Computational pathology, mixture of experts, multiple instance learning,
optimal transport, whole-slide image.
\end{IEEEkeywords}

\vspace{-2mm}
\section{Introduction}

Whole-slide images (WSIs) are gigapixel tissue scans used in computational pathology for tasks such as cancer subtyping and tumour grading. Since only slide-level labels are typically available, WSI classification is commonly formulated as a weakly supervised Multiple Instance Learning (MIL) problem~\cite{ilse2018abmil,lu2021clam}, in which each slide is cropped into patches that form a bag. The patches are usually encoded as frozen embeddings by a pathology foundation model~\cite{chen2024uni,gigapath}, and the MIL model must locate sparse, local, and spatially clustered diagnostic evidence among heterogeneous tissue regions to predict the slide label. 
Attention and clustering methods (ABMIL~\cite{ilse2018abmil}, CLAM~\cite{lu2021clam}, DSMIL~\cite{li2021dsmil}, DTFD-MIL~\cite{zhang2022dtfd}, ACMIL~\cite{zhang2024acmil}) identify or regularise discriminative instances. Transformer, low-rank, sequence, and graph aggregators (TransMIL~\cite{shao2021transmil}, ILRA~\cite{xiang2023ilra}, RRT-MIL~\cite{tang2024rrtmil}, MambaMIL~\cite{yang2024mambamil}, TAD-Graph~\cite{tadgraph}) model interactions between instances. Most of these methods, however, aggregate all instances through one shared pathway or a few pooling branches. Morphologically distinct populations then share a single parameter space, which limits evidence separation and makes the learned decision harder to interpret.

Mixture-of-Experts (MoE) methods offer a natural way to address this limitation by replacing a single shared transformation with multiple specialised subnetworks and a router that assigns each input to one or more experts. In pathology, MAMMOTH~\cite{shao2026mammoth} adds factorised mini-expert modules before the aggregator and PAMoE~\cite{wu2025pamoe} uses prototype-guided expert routing; outside pathology, Graph of Tokens~\cite{nguyen2025graphoftokens} stabilises sparse routing using token similarity. However, expert-based aggregation shifts the bottleneck from pooling to routing. Standard softmax routing assigns each instance independently and imposes no explicit constraint on the aggregate mass received by each expert. If one expert receives consistently higher gating scores, it can absorb most instances and reduce the MoE to a near-single-pathway model~\cite{fedus2022switch}. \rev{Existing balancing mechanisms regulate expert utilisation through auxiliary penalties~\cite{fedus2022switch}, adaptive routing biases~\cite{wang2024auxiliary}, or fixed token-count capacities~\cite{zhou2022expertchoice}. These act on the loss, routing scores, or token counts, rather than prescribing each expert's total weighted routing mass.} In WSIs, spatial structure adds a further problem: neighbouring patches often belong to the same tissue compartment, yet patch-wise routing can assign them inconsistently when spatial context is ignored~\cite{fang2024sammil}, weakening interpretability and destabilising expert learning.

Optimal transport (OT) suits this routing problem as it moves mass between two distributions under explicit marginal constraints, and its entropic form is solved efficiently by Sinkhorn iterations~\cite{cuturi2013sinkhorn}. In pathology, OTSurv~\cite{ren2025otsurv} showed that Sinkhorn-style transport can improve weakly supervised WSI modelling, but existing OT-based pathology models use transport mainly for aggregation rather than to control MoE dispatch and constrain expert load.

To address these challenges, we propose ROAM (\textbf{R}egion-graph \textbf{O}ptim\textbf{A}l-transport \textbf{M}ixture-of-experts), a spatially aware MoE-MIL aggregator for WSI classification. 
ROAM introduces three routing mechanisms. First, instead of routing isolated patches, it compresses dense patch bags into spatial region tokens by grid binning, so expert assignment is performed over local tissue neighbourhoods. Second, it formulates region-to-expert assignment as a capacity-constrained entropic optimal transport problem~\cite{cuturi2013sinkhorn}. \rev{Sinkhorn scaling approximates the prescribed expert-mass marginals in the dense plan. Top-$k$ sparsification subsequently modifies these marginals, making dense balancing a prior on sparse dispatch rather than an exact sparse-load constraint.} Third, to reduce spatial fragmentation, ROAM applies graph regularisation within the Sinkhorn iterations, encouraging neighbouring tissue regions to have coherent routing distributions. Our key contributions are:
\begin{itemize} 
    \item We propose ROAM, a spatially aware MoE-MIL aggregator that routes region tokens to attention-pooling experts by capacity-constrained OT with graph regularisation.

\item Across 17 baselines, four WSI benchmarks, and two frozen foundation-model encoders, ROAM is best or tied-best in 7 of 10 encoder--task settings.

\item Interpretability analysis suggests that ROAM experts develop routing preferences for tumour, stroma, and normal tissue without tissue-level supervision.
\end{itemize}

\vspace{-1mm}
\section{Methodology}
\label{sec:method}

\begin{figure*}[t]
\centering
\includegraphics[width=0.95\textwidth]{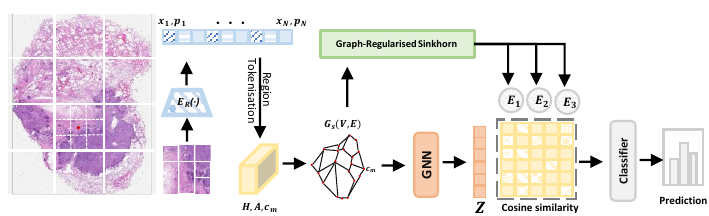}
\vspace{-2mm}
\caption{Overview of ROAM. Patch embeddings form region tokens; a routing GNN parameterises expert-assignment costs, graph-regularised Sinkhorn OT allocates region mass under capacity constraints, and expert-specific attention outputs are fused for prediction.}
\label{fig:method}
\vspace{-3mm}
\end{figure*}

In MIL, a WSI is represented as a bag
$\mathcal{B}=\{(\mathbf{x}_i,\mathbf{p}_i)\}_{i=1}^{N}$, where each patch $i$
has a frozen embedding $\mathbf{x}_i\in\mathbb{R}^{d_{\mathrm{in}}}$ and a slide
coordinate $\mathbf{p}_i\in\mathbb{R}^{2}$. The model predicts slide-level logits
$\hat{\mathbf{y}}=f_{\theta}(\mathcal{B})$ and is trained using only the
slide-level label $y$. Our ROAM (Fig.~\ref{fig:method}) consists of four stages: region
tokenisation, graph-regularised Sinkhorn routing, per-expert gated-attention
pooling, and expert fusion for prediction.

\vspace{-1mm}
\subsection{Region Tokenisation}
\vspace{-1mm}

We first project patch embeddings to the working dimension as
$\mathbf{h}_i=\varphi(\mathbf{x}_i)$, where
$\varphi:\mathbb{R}^{d_{\mathrm{in}}}\rightarrow\mathbb{R}^{d}$ is a
lightweight MLP consisting of a linear layer, nonlinearity, and dropout.

To make routing spatially local and computationally tractable, we compress the
patch bag into region tokens by grid binning.
Empty bins are discarded, and $M$ denotes the number of non-empty regions.
\rev{In this paper, we use a $16\times16$ grid after independently scaling each coordinate axis to $[0,1]$, giving $M\le256$ occupied regions.}
Let
$\rho(i)\in\{1,\dots,M\}$ be the region assignment of patch $i$, and let
$R_m=\{i:\rho(i)=m\}$ be the set of patches in region $m$. For each region, we
compute the region feature
$\mathbf{h}^{0}_m=|R_m|^{-1}\sum_{i\in R_m}\mathbf{h}_i$, the region size $A_m=|R_m|$, and the centroid
$\mathbf{c}_m=|R_m|^{-1}\sum_{i\in R_m}\mathbf{p}_i$.
Stacking all regions gives
$\mathbf{H}^{0}\in\mathbb{R}^{M\times d}$ and
$\mathbf{A}\in\mathbb{R}^{M}$.

Region tokenisation defines routing units rather than a stronger encoder, and reduces the expert-assignment cost from $O(NE)$ to $O(ME)$, where $E$ is the number of experts.
\vspace{-1mm}
\subsection{Capacity-Constrained Optimal Transport Routing}
\vspace{-1mm}
\label{sec:ot}

Here we assign the $M$ spatial region tokens to $E$ experts while controlling the
aggregate load received by each expert. Let
$\Pi\in\mathbb{R}_{+}^{M\times E}$ denote the routing plan, where
$\Pi_{m,e}$ is the mass transported from region token $m$ to expert $e$.

\noindent\textbf{Routing context via spatial region graph.}
To route with local spatial context rather than each region independently, we build a $k_{\mathrm{NN}}$ graph $\mathcal{G}_s$ over the region centroids $\{\mathbf{c}_m\}_{m=1}^{M}$. A two-layer graph neural network (GNN) produces context-enriched routing
embeddings $\mathbf{Z}=\mathrm{GNN}(\mathbf{H}^{0},\mathcal{G}_s)\in\mathbb{R}^{M\times d}$,
where $\mathbf{z}_m$ denotes the $m$-th row of $\mathbf{Z}$.
\rev{The routing embeddings $\mathbf{Z}$ parameterise routing costs and region supply masses; the experts aggregate the original region features $\mathbf{H}^{0}$ in Sec.~\ref{sec:aggregation}.}

\noindent\textbf{Transport cost.}
Each expert $e$ has a learnable prototype $\boldsymbol{\mu}_e\in\mathbb{R}^{d}$, and
the region-to-expert cost is the cosine dissimilarity $C_{m,e}=1-\cos(\mathbf{z}_m,\boldsymbol{\mu}_e)$, forming the cost matrix $\mathbf{C}\in\mathbb{R}^{M\times E}$.

\noindent\textbf{Entropic OT with capacity marginals.}
\rev{To give greater weight to locally distinct regions, we set supply masses $\mathbf{r}\in\Delta_M$ by $r_m\propto A_m(1+0.2u_m)$, normalised so that $\sum_m r_m=1$. Here $u_m$ is the mean Euclidean distance between $\mathbf{z}_m$ and its neighbours' routing embeddings, linearly rescaled to $[0,1]$ across the slide. Expert capacities $\mathbf{q}\in\Delta_E$ are uniform, with $q_e=1/E$.} The dense routing plan
is obtained by solving:
\begin{equation}
\begin{aligned}
\Pi^{\star}=\arg\min_{\Pi\ge 0}
&\langle \Pi,\mathbf{C}\rangle
+\varepsilon_{\mathrm{ot}}\textstyle\sum_{m,e}
\Pi_{m,e}(\log\Pi_{m,e}-1)\\
\text{s.t.}\;
&\Pi\mathbf{1}_{E}=\mathbf{r},\quad
\Pi^{\top}\mathbf{1}_{M}=\mathbf{q},
\end{aligned}
\label{eq:ot}
\end{equation}
where $\varepsilon_{\mathrm{ot}}>0$ is the entropic regularisation strength; the problem is solved by Sinkhorn scaling. This formulation controls expert utilisation through global constraints on the routing plan: the row marginal preserves each region's supply mass, and the column marginal prescribes each expert's total mass in the dense plan $\Pi^{\star}$, without auxiliary load-balancing losses~\cite{fedus2022switch}.

\vspace{-1mm}
\subsection{Graph-Regularised Sinkhorn Iterations}
\vspace{-1mm}
\label{sec:graph_sink}
Capacity-constrained OT controls expert mass but does not align neighbouring regions' routing:
adjacent regions from the same tissue structure may split across experts.
To promote spatially coherent assignments, we apply graph regularisation to the log-transport plan between blocks of Sinkhorn updates:
\begin{equation}
\begin{aligned}
\log\Pi_{m,:} \leftarrow\;
&(1-\lambda_s)\,\log\Pi_{m,:}\\
&+ \lambda_s \sum_{n\in\mathcal{N}_s(m)} w_{mn}\,\log\Pi_{n,:},
\end{aligned}
\label{eq:diffusion}
\end{equation}
where $\Pi_{m,:}$ denotes the routing distribution of region $m$,
$\mathcal{N}_s(m)$ denotes its spatial neighbours, and
$w_{mn}=1/|\mathcal{N}_s(m)|$ are uniform neighbour weights.
The parameter
$\lambda_s\in[0,1]$ controls the regularisation strength. \rev{Each regularisation step is followed by Sinkhorn projections targeting the prescribed marginals}, giving the final plan $\bar{\Pi}$, which is spatially smoother while approximately satisfying the capacity constraints. Setting $\lambda_s=0$ recovers standard Sinkhorn (Sec.~\ref{sec:ablation}).

\vspace{-1mm}
\subsection{Sparse Dispatch and Expert Aggregation}
\vspace{-1mm}
\label{sec:aggregation}

\noindent\textbf{Top-$k$ sparsification.}
We retain the $k_{\mathrm{top}}$ largest entries per row of $\bar{\Pi}$ and rescale them
to preserve the row marginal $r_m$:
\begin{equation}
\gamma_{m,e}=
\begin{cases}
r_m\,\bar{\Pi}_{m,e}/\kappa_m, & e\in\mathrm{top}\text{-}k_{\mathrm{top}}(m),\\[2pt]
0, & \text{otherwise},
\end{cases}
\label{eq:topk}
\end{equation}
where $\kappa_m=\sum_{e'\in\mathrm{top}\text{-}k_{\mathrm{top}}(m)}\bar{\Pi}_{m,e'}$.
This gives the sparse dispatch $\boldsymbol{\gamma}$, with support $\mathcal{S}_e=\{m:\gamma_{m,e}>0\}$ for expert $e$. \rev{The top-$k_{\mathrm{top}}$ step preserves region mass but generally changes expert loads.}

\noindent\textbf{Per-expert gated attention pooling.}
Each expert $e$ applies an independent gated-attention
pooler~\cite{ilse2018abmil} over its support $\mathcal{S}_e$, using the region features $\mathbf{H}^{0}$:
\begin{equation}
\begin{aligned}
s_e(m) &= \mathbf{w}_e^{\top}
\bigl[\tanh(\mathbf{V}_e\mathbf{h}^{0}_m)
    \odot\sigma(\mathbf{U}_e\mathbf{h}^{0}_m)\bigr],\\
\beta^{(e)}_m &= \softmax_{m\in\mathcal{S}_e}
\bigl(s_e(m)+\log(\gamma_{m,e}+\delta)\bigr),
\end{aligned}
\label{eq:expert_attn}
\end{equation}
where $\delta>0$ avoids $\log 0$, $\sigma$ is the sigmoid, and $\mathbf{w}_e,\mathbf{V}_e,\mathbf{U}_e$ are learnable attention parameters with hidden dimension $d_{\mathrm{attn}}$. The expert output is ${\mathbf{o}_e=\sum_{m\in\mathcal{S}_e}\beta^{(e)}_m\,\mathbf{h}^{0}_m}$.

The dispatch weight $\gamma_{m,e}$ selects each expert's support and, through OT-guided pooling, modulates attention within it, with $\beta^{(e)}_m\propto(\gamma_{m,e}+\delta)\exp s_e(m)$. The \emph{w/o OT-guided pooling} ablation omits $\log(\gamma_{m,e}+\delta)$, while the \emph{detach routing weights} ablation replaces it with $\log(\mathrm{sg}[\gamma_{m,e}]+\delta)$, where $\mathrm{sg}$ denotes stop-gradient. Eq.~\eqref{eq:expert_attn} shows one head; in practice, each expert uses two heads that score the full features but pool separate $d/2$-dimensional subspaces, concatenated into $\mathbf{o}_e\in\mathbb{R}^{d}$.

\noindent\textbf{Expert fusion and slide prediction.}
Expert outputs are fused by gated attention and classified together with a routing-profile embedding $\eta(\boldsymbol{\gamma})$: $\hat{\mathbf{y}}=\mathrm{MLP}([\sum_{e}g_e\mathbf{o}_e;\eta(\boldsymbol{\gamma})])$ with $g_e=\softmax_{e}(\psi(\mathbf{o}_e))$, where $\psi$ is a gating MLP and $[\cdot\,;\cdot]$ denotes concatenation.

\rev{The routing-profile embedding complements the pooled expert representations with each expert's dispatched load and allocation entropy.} Let
$L_e=\sum_m\gamma_{m,e}$ be the dispatched load of expert $e$, and define
$\tilde{\gamma}_{m,e}=\gamma_{m,e}/(L_e+\delta)$. We compute $\eta(\boldsymbol{\gamma})=\mathrm{MLP}\bigl([\,L_e\,;\,\mathcal{H}(\tilde{\boldsymbol{\gamma}}_{\cdot,e})\,]_{e=1}^{E}\bigr)$,
where
$\mathcal{H}(\tilde{\boldsymbol{\gamma}}_{\cdot,e})
=-\sum_m \tilde{\gamma}_{m,e}\log(\tilde{\gamma}_{m,e}+\delta)$ \rev{measures how evenly expert $e$'s dispatched mass is distributed across regions.} \rev{We summarise the sparse dispatch $\boldsymbol{\gamma}$ rather than $\bar{\Pi}$, because $\bar{\Pi}$ targets fixed column masses ($q_e=1/E$), whereas the sparse loads $L_e$ vary across slides. Expert pooling does not explicitly retain this utilisation information, since its attention weights are normalised within each expert.}

\vspace{-1mm}
\section{Experimental Setup}
\label{sec:setup}

\noindent\textbf{Datasets.} We use four WSI classification tasks from three public sources. The Cancer Genome Atlas (TCGA)~\cite{tcga} provides three binary tasks: NSCLC (LUAD vs.\ LUSC; 1{,}043 slides, 946 patients), BRCA (IDC vs.\ non-IDC; 1{,}126 slides, 1{,}055 patients), and CRC (COAD vs.\ READ; 600 slides, 591 patients). The Clinical Proteomic Tumor Analysis Consortium (CPTAC)~\cite{cptac} lung cohort (2{,}206 slides, 453 patients) is used only as an independent external test set for NSCLC. The Prostate cANcer graDe Assessment (PANDA) dataset~\cite{panda} contributes 10{,}202 curated prostate biopsies graded on the six-level ISUP scale.

\noindent\textbf{Baselines.} We compare ROAM with 17 baselines (Table~\ref{tab:main_uni2h})~\cite{ilse2018abmil,zhang2024acmil,lu2021clam,li2021dsmil,zhang2022dtfd,shao2021transmil,xiang2023ilra,tang2024rrtmil,yang2024mambamil,tadgraph,shao2026mammoth,wu2025pamoe,ren2025otsurv}: pooling, attention- and clustering-based, transformer, sequence, graph, and low-rank MIL aggregators, and recent MoE and OT-based aggregators.

\noindent\textbf{Encoders, evaluation protocol, and metrics.}
For each of the two pathology foundation-model encoders, UNI2-h~\cite{chen2024uni} and GigaPath~\cite{gigapath}, all methods use the same pre-extracted frozen patch embeddings, patch coordinates, fold splits, and training protocol. The three TCGA subtyping tasks use patient-stratified 5-fold cross-validation, with the five NSCLC fold models also tested on CPTAC, and PANDA uses ISUP-grade-stratified 5-fold cross-validation. We report slide-level AUC for the binary tasks and quadratic weighted kappa (QWK) for six-class PANDA grading.

\noindent\textbf{Implementation details.} All aggregators are trained on the frozen patch features with AdamW, cosine learning-rate decay with 5-epoch warmup, cross-entropy, batch size 1, dropout 0.25, gradient clipping (max norm 1.0), and up to 200 epochs with early stopping (patience 20); ROAM uses learning rate $5{\times}10^{-4}$ and weight decay $1{\times}10^{-4}$. Bags exceeding 4{,}096 patches are randomly subsampled during training, while full bags are used at evaluation. ROAM uses $d{=}512$, \rev{up to 256 region tokens}, a $k_{\mathrm{NN}}{=}8$ region graph, $E{=}8$ experts with top-$2$ dispatch, \rev{a two-layer GATv2~\cite{brody2022attentive} with four attention heads for routing}, $\varepsilon_{\mathrm{ot}}=0.1$, $T=20$ Sinkhorn iterations interleaved with 3 regularisation steps ($\lambda_s=0.1$), and expert-attention hidden dimension $d_{\mathrm{attn}}=64$. All experiments run on one NVIDIA A100 40\,GB GPU. Parameters, GFLOPs (single forward pass), and latency (mean of 20 passes, batch size~1) are measured for the aggregator alone at $N=10{,}000$ patches, as all methods share the frozen encoder.

\vspace{-1mm}
\section{Results and Analysis}

\begin{table*}[ht]
\centering
\caption{\textbf{WSI benchmark results with UNI2-h and GigaPath encoders} (mean$\pm$std over five folds). NSCLC reports internal AUC on TCGA (\emph{int.}) and external AUC on CPTAC (\emph{ext.}), computed with the five TCGA fold models; BRCA and CRC report internal AUC, and PANDA internal QWK. Best per column within each encoder is in \textbf{bold} and second best is \underline{underlined}.}
\vspace{-2mm}
\label{tab:main_uni2h}
\renewcommand{\arraystretch}{0.88}
\resizebox{0.95\textwidth}{!}{%
\begin{tabular}{l|ccccc|ccccc}
\toprule
\multirow{3}{*}{\textbf{Method}} &
\multicolumn{5}{c|}{\textbf{UNI2-h}} &
\multicolumn{5}{c}{\textbf{GigaPath}} \\
\cmidrule(lr){2-6}\cmidrule(lr){7-11}
& \multicolumn{2}{c}{\textbf{NSCLC (LUAD/LUSC)}} & {\textbf{BRCA}} & {\textbf{CRC}} & \multicolumn{1}{c|}{\textbf{PANDA}}
& \multicolumn{2}{c}{\textbf{NSCLC (LUAD/LUSC)}} & {\textbf{BRCA}} & {\textbf{CRC}} & {\textbf{PANDA}} \\
\cmidrule(lr){2-3}\cmidrule(lr){7-8}
& \emph{int.} AUC$\uparrow$ & \emph{ext.} AUC$\uparrow$ & \emph{int.} AUC$\uparrow$ & \emph{int.} AUC$\uparrow$ & \emph{int.} QWK$\uparrow$
& \emph{int.} AUC$\uparrow$ & \emph{ext.} AUC$\uparrow$ & \emph{int.} AUC$\uparrow$ & \emph{int.} AUC$\uparrow$ & \emph{int.} QWK$\uparrow$ \\
\midrule
MambaMIL~\cite{yang2024mambamil} & 0.932{\scriptsize$\pm$0.008} & 0.741{\scriptsize$\pm$0.041} & 0.829{\scriptsize$\pm$0.019} & 0.656{\scriptsize$\pm$0.035} & 0.914{\scriptsize$\pm$0.009} & 0.937{\scriptsize$\pm$0.012} & 0.713{\scriptsize$\pm$0.017} & 0.862{\scriptsize$\pm$0.026} & 0.618{\scriptsize$\pm$0.048} & 0.901{\scriptsize$\pm$0.003} \\
OTSurv~\cite{ren2025otsurv} & 0.964{\scriptsize$\pm$0.014} & 0.786{\scriptsize$\pm$0.021} & 0.884{\scriptsize$\pm$0.017} & 0.661{\scriptsize$\pm$0.055} & 0.905{\scriptsize$\pm$0.032} & 0.962{\scriptsize$\pm$0.013} & 0.797{\scriptsize$\pm$0.016} & 0.890{\scriptsize$\pm$0.015} & 0.671{\scriptsize$\pm$0.017} & 0.906{\scriptsize$\pm$0.004} \\
MeanPool & 0.965{\scriptsize$\pm$0.013} & 0.800{\scriptsize$\pm$0.018} & 0.881{\scriptsize$\pm$0.023} & 0.671{\scriptsize$\pm$0.046} & 0.893{\scriptsize$\pm$0.012} & 0.964{\scriptsize$\pm$0.012} & 0.823{\scriptsize$\pm$0.015} & 0.889{\scriptsize$\pm$0.015} & 0.606{\scriptsize$\pm$0.032} & 0.872{\scriptsize$\pm$0.009} \\
TAD-Graph~\cite{tadgraph} & 0.971{\scriptsize$\pm$0.016} & 0.818{\scriptsize$\pm$0.027} & 0.897{\scriptsize$\pm$0.019} & 0.672{\scriptsize$\pm$0.046} & \textbf{0.917{\scriptsize$\pm$0.005}} & 0.972{\scriptsize$\pm$0.019} & 0.812{\scriptsize$\pm$0.049} & 0.901{\scriptsize$\pm$0.017} & 0.683{\scriptsize$\pm$0.030} & 0.905{\scriptsize$\pm$0.005} \\
MaxPool & 0.964{\scriptsize$\pm$0.017} & 0.823{\scriptsize$\pm$0.021} & 0.867{\scriptsize$\pm$0.023} & 0.636{\scriptsize$\pm$0.046} & 0.811{\scriptsize$\pm$0.015} & 0.964{\scriptsize$\pm$0.015} & 0.812{\scriptsize$\pm$0.014} & 0.890{\scriptsize$\pm$0.017} & 0.596{\scriptsize$\pm$0.095} & 0.797{\scriptsize$\pm$0.006} \\
ILRA~\cite{xiang2023ilra} & \underline{0.974{\scriptsize$\pm$0.012}} & 0.827{\scriptsize$\pm$0.023} & 0.898{\scriptsize$\pm$0.021} & \textbf{0.702{\scriptsize$\pm$0.022}} & 0.914{\scriptsize$\pm$0.005} & 0.968{\scriptsize$\pm$0.017} & 0.821{\scriptsize$\pm$0.012} & 0.899{\scriptsize$\pm$0.021} & \textbf{0.704{\scriptsize$\pm$0.027}} & \underline{0.907{\scriptsize$\pm$0.005}} \\
CLAM-MB~\cite{lu2021clam} & 0.969{\scriptsize$\pm$0.020} & 0.831{\scriptsize$\pm$0.017} & 0.901{\scriptsize$\pm$0.021} & 0.697{\scriptsize$\pm$0.050} & 0.911{\scriptsize$\pm$0.009} & \underline{0.974{\scriptsize$\pm$0.017}} & 0.808{\scriptsize$\pm$0.013} & 0.903{\scriptsize$\pm$0.020} & 0.691{\scriptsize$\pm$0.027} & 0.900{\scriptsize$\pm$0.007} \\
RRT-MIL~\cite{tang2024rrtmil} & 0.973{\scriptsize$\pm$0.015} & 0.831{\scriptsize$\pm$0.012} & \textbf{0.907{\scriptsize$\pm$0.023}} & 0.676{\scriptsize$\pm$0.049} & 0.896{\scriptsize$\pm$0.002} & 0.973{\scriptsize$\pm$0.015} & 0.823{\scriptsize$\pm$0.013} & 0.905{\scriptsize$\pm$0.019} & 0.637{\scriptsize$\pm$0.022} & 0.886{\scriptsize$\pm$0.002} \\
DTFD-MIL~\cite{zhang2022dtfd} & 0.973{\scriptsize$\pm$0.014} & 0.835{\scriptsize$\pm$0.014} & 0.900{\scriptsize$\pm$0.013} & 0.689{\scriptsize$\pm$0.041} & 0.913{\scriptsize$\pm$0.005} & 0.972{\scriptsize$\pm$0.015} & \textbf{0.845{\scriptsize$\pm$0.027}} & 0.902{\scriptsize$\pm$0.019} & \underline{0.701{\scriptsize$\pm$0.021}} & 0.905{\scriptsize$\pm$0.004} \\
TransMIL~\cite{shao2021transmil} & \underline{0.974{\scriptsize$\pm$0.015}} & 0.836{\scriptsize$\pm$0.023} & \underline{0.905{\scriptsize$\pm$0.018}} & 0.677{\scriptsize$\pm$0.036} & 0.884{\scriptsize$\pm$0.008} & 0.972{\scriptsize$\pm$0.019} & 0.818{\scriptsize$\pm$0.012} & 0.902{\scriptsize$\pm$0.022} & 0.654{\scriptsize$\pm$0.012} & 0.877{\scriptsize$\pm$0.007} \\
ABMIL~\cite{ilse2018abmil} & \underline{0.974{\scriptsize$\pm$0.012}} & 0.836{\scriptsize$\pm$0.002} & 0.903{\scriptsize$\pm$0.020} & 0.693{\scriptsize$\pm$0.026} & 0.913{\scriptsize$\pm$0.012} & 0.970{\scriptsize$\pm$0.018} & 0.832{\scriptsize$\pm$0.019} & 0.904{\scriptsize$\pm$0.013} & 0.693{\scriptsize$\pm$0.035} & 0.905{\scriptsize$\pm$0.006} \\
PAMoE~\cite{wu2025pamoe} & 0.972{\scriptsize$\pm$0.016} & 0.837{\scriptsize$\pm$0.053} & 0.901{\scriptsize$\pm$0.018} & 0.696{\scriptsize$\pm$0.028} & 0.885{\scriptsize$\pm$0.007} & 0.972{\scriptsize$\pm$0.015} & 0.806{\scriptsize$\pm$0.023} & \underline{0.907{\scriptsize$\pm$0.021}} & 0.673{\scriptsize$\pm$0.028} & 0.880{\scriptsize$\pm$0.004} \\
MAMMOTH-TransM~\cite{shao2026mammoth} & 0.972{\scriptsize$\pm$0.017} & 0.837{\scriptsize$\pm$0.022} & 0.897{\scriptsize$\pm$0.015} & \underline{0.699{\scriptsize$\pm$0.039}} & 0.891{\scriptsize$\pm$0.003} & 0.973{\scriptsize$\pm$0.013} & 0.839{\scriptsize$\pm$0.018} & \underline{0.907{\scriptsize$\pm$0.020}} & 0.650{\scriptsize$\pm$0.032} & 0.880{\scriptsize$\pm$0.004} \\
ACMIL~\cite{zhang2024acmil} & 0.973{\scriptsize$\pm$0.015} & 0.841{\scriptsize$\pm$0.016} & 0.891{\scriptsize$\pm$0.017} & 0.697{\scriptsize$\pm$0.007} & 0.911{\scriptsize$\pm$0.004} & 0.972{\scriptsize$\pm$0.017} & 0.832{\scriptsize$\pm$0.010} & 0.900{\scriptsize$\pm$0.021} & 0.693{\scriptsize$\pm$0.026} & 0.903{\scriptsize$\pm$0.009} \\
MAMMOTH-ABMIL~\cite{shao2026mammoth} & 0.972{\scriptsize$\pm$0.016} & 0.842{\scriptsize$\pm$0.028} & 0.897{\scriptsize$\pm$0.014} & 0.696{\scriptsize$\pm$0.039} & 0.892{\scriptsize$\pm$0.005} & 0.967{\scriptsize$\pm$0.026} & \underline{0.844{\scriptsize$\pm$0.009}} & 0.900{\scriptsize$\pm$0.019} & 0.695{\scriptsize$\pm$0.023} & 0.874{\scriptsize$\pm$0.005} \\
CLAM-SB~\cite{lu2021clam} & 0.972{\scriptsize$\pm$0.018} & 0.842{\scriptsize$\pm$0.018} & 0.904{\scriptsize$\pm$0.021} & 0.697{\scriptsize$\pm$0.022} & \underline{0.915{\scriptsize$\pm$0.005}} & 0.973{\scriptsize$\pm$0.017} & 0.833{\scriptsize$\pm$0.022} & 0.902{\scriptsize$\pm$0.021} & 0.676{\scriptsize$\pm$0.043} & 0.903{\scriptsize$\pm$0.004} \\
DSMIL~\cite{li2021dsmil} & 0.969{\scriptsize$\pm$0.018} & \underline{0.844{\scriptsize$\pm$0.016}} & 0.897{\scriptsize$\pm$0.014} & 0.687{\scriptsize$\pm$0.032} & 0.861{\scriptsize$\pm$0.003} & 0.966{\scriptsize$\pm$0.018} & 0.816{\scriptsize$\pm$0.008} & 0.899{\scriptsize$\pm$0.020} & 0.658{\scriptsize$\pm$0.016} & 0.857{\scriptsize$\pm$0.006} \\
\hl{\textbf{ROAM (ours)}} & \textbf{\hl{0.976{\scriptsize$\pm$0.015}}} & \textbf{\hl{0.855{\scriptsize$\pm$0.010}}} & \underline{\hl{0.905{\scriptsize$\pm$0.014}}} & \underline{\hl{0.699{\scriptsize$\pm$0.030}}} & \textbf{\hl{0.917{\scriptsize$\pm$0.003}}} & \textbf{\hl{0.976{\scriptsize$\pm$0.016}}} & \textbf{\hl{0.845{\scriptsize$\pm$0.007}}} & \textbf{\hl{0.908{\scriptsize$\pm$0.020}}} & \hl{0.673{\scriptsize$\pm$0.014}} & \textbf{\hl{0.908{\scriptsize$\pm$0.008}}} \\
\bottomrule
\end{tabular}%
}
\vspace{-3mm}
\end{table*}

\vspace{-1mm}
\subsection{Quantitative Analysis}
\vspace{-1mm}
Table~\ref{tab:main_uni2h} compares ROAM with 17 baselines on two frozen patch encoders. ROAM is best or tied-best in 7 of the 10 encoder--task settings and in the top two in 9 of 10. With UNI2-h on NSCLC, it has the best internal AUC ($0.976$) and the best external CPTAC AUC ($0.855$), $1.1$ points above the next-best baseline, DSMIL~\cite{li2021dsmil} ($0.844$). With GigaPath, it again has the best internal AUC ($0.976$) and ties DTFD-MIL~\cite{zhang2022dtfd} for the best external AUC ($0.845$). CRC is the main exception. ROAM ties for second there under UNI2-h ($0.699$ vs.\ $0.702$ for ILRA~\cite{xiang2023ilra}) but falls to $0.673$ under GigaPath. Because COAD and READ differ mainly in anatomical site rather than histology, experts have few tissue compartments to separate.

Under UNI2-h, ROAM exceeds the MoE baselines on external NSCLC by $1.3$ AUC points (MAMMOTH-ABMIL~\cite{shao2026mammoth}) and $1.8$ points (PAMoE~\cite{wu2025pamoe}). Its PANDA QWK of $0.917$ is tied best and $2.5$ points above the strongest MoE baseline.

\noindent\textbf{Computational cost.} With UNI2-h on NSCLC, ROAM's external AUC of $0.855$ ($1.9$ points above ABMIL) comes at $16.4$ GFLOPs, $3.31$M parameters, and $8.9$\,ms per bag: less compute than ABMIL, CLAM, DSMIL, and ILRA ($\approx 21$ GFLOPs) and far less than TransMIL, RRT-MIL, MambaMIL, TAD-Graph, and PAMoE ($99.6$--$262.5$ GFLOPs), with PAMoE requiring $16.0$ times ROAM's GFLOPs and $3.4$ times its parameters. Despite fewer GFLOPs, ROAM is slower than simple attention models, but faster than PAMoE, TransMIL, RRT-MIL, and OTSurv.

\vspace{-1mm}
\subsection{Interpretability Analysis}
\vspace{-1mm}
\label{sec:interp}
We analyse ROAM's routing with two complementary tests. We first inspect, on unannotated CPTAC slides, whether the router uses multiple experts and forms spatially coherent territories. WSSS4LUAD~\cite{wsss4luad} then tests whether expert routing is associated with annotated tissue types.

\begin{figure}[t]
\centering
\includegraphics[width=0.9\columnwidth]{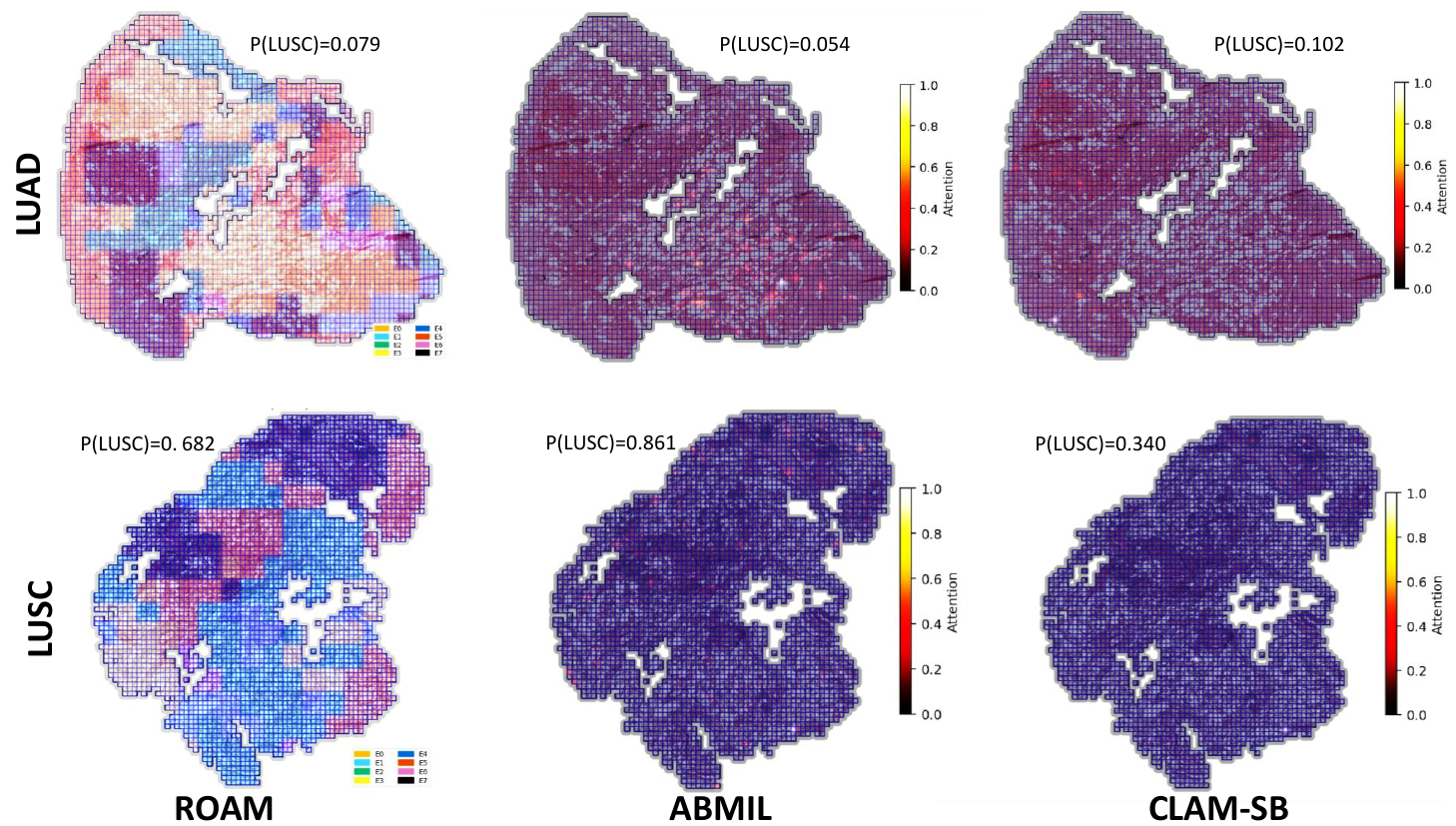}
\vspace{-2mm}
\caption{Expert routing on external CPTAC NSCLC slides.
Two slides are shown (top: LUAD; bottom: LUSC), with numbers denoting
$P(\mathrm{LUSC})$. ROAM shows the dominant routed expert for each spatial
region. ABMIL and CLAM-SB show single attention heatmaps, normalised for
visualisation.}
\label{fig:routing}
\vspace{-4mm}
\end{figure}

\noindent\textbf{Spatially coherent expert routing.} On both external CPTAC slides in Fig.~\ref{fig:routing}, ROAM gives the
correct subtype prediction and assigns regions to multiple experts,
rather than using one expert everywhere. The expert labels form contiguous
territories, which is consistent with the capacity-constrained graph routing:
the capacity marginal keeps multiple experts active, and graph regularisation reduces isolated region-level switches. ABMIL and CLAM-SB instead provide scalar attention maps that highlight a few scattered patches but rank all evidence on one scale. Since CPTAC has no tissue masks, the tissue meaning of ROAM's expert territories is tested next.

\begin{figure}[t]
\centering
\includegraphics[width=\columnwidth]{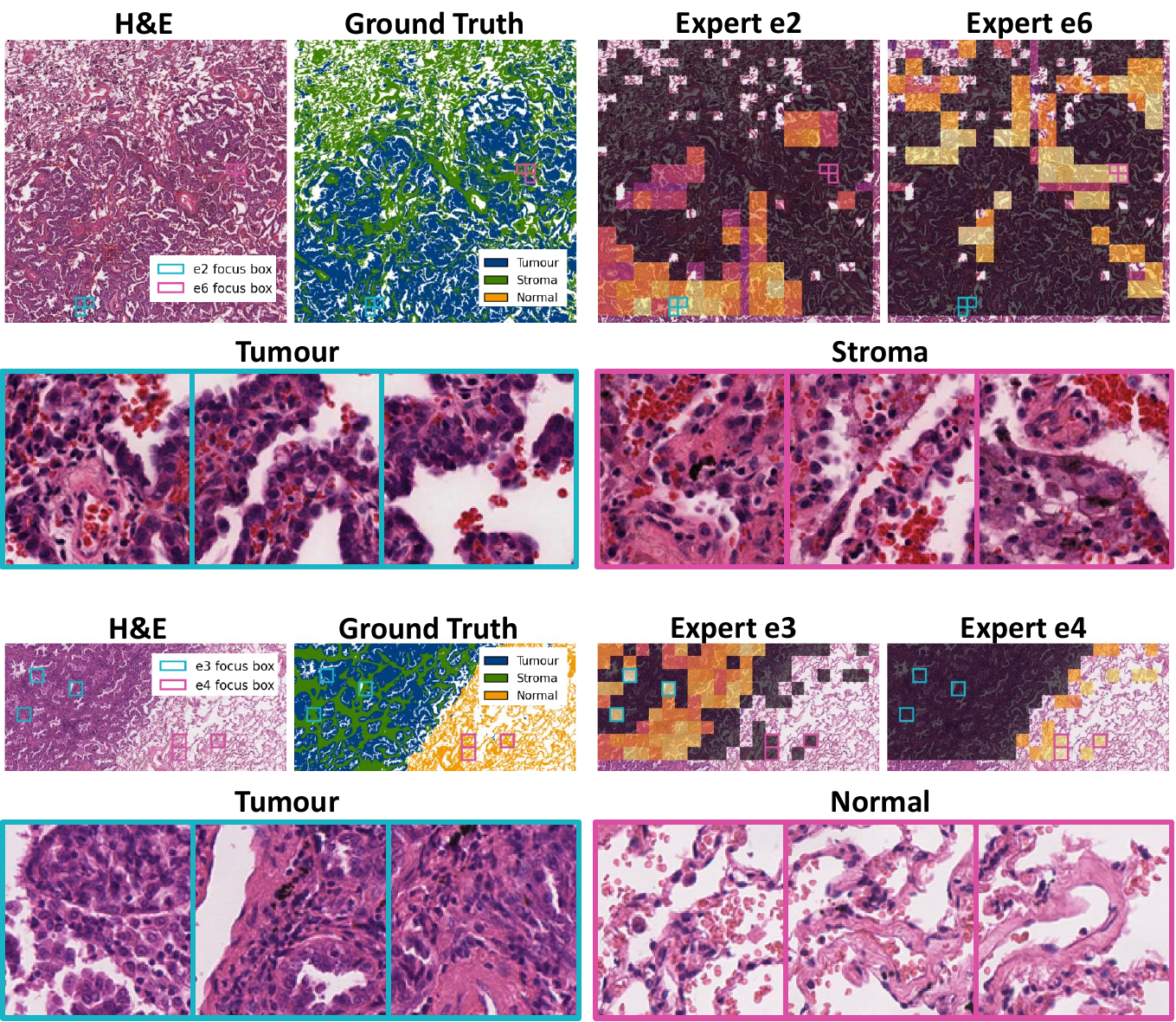}
\vspace{-2mm}
\caption{Expert routing vs.\ tissue ground truth on WSSS4LUAD.
Two annotated fields are shown with H\&E, tissue masks, and expert routing
weights. The selected tumour experts ($e_2$, $e_3$) and non-tumour experts
($e_6$, $e_4$) emphasise different tissue types. Boxes mark top-routed patches.}
\vspace{-4mm}
\label{fig:wsss}
\end{figure}

\noindent\textbf{Morphology-associated specialisation.} WSSS4LUAD~\cite{wsss4luad} is a lung adenocarcinoma cohort with per-pixel tissue annotations. ROAM is trained only with
slide-level LUAD/LUSC labels and never observes tissue masks. We evaluate whether each expert's dispatch weight $\gamma_{\cdot,e}$
(Eq.~\eqref{eq:topk}) ranks annotated tiles from each tissue type. Across $7{,}885$ annotated tiles from $22$ regions of interest, several experts show
measurable tissue preference: $e_2$ and $e_3$ rank tumour tiles with AUCs of
$0.65$ and $0.69$, $e_4$ and $e_6$ rank normal tissue with AUCs of $0.77$ and
$0.70$, and $e_6$ also ranks stroma with an AUC of $0.64$. In Fig.~\ref{fig:wsss}, $e_2$ (tumour) contrasts with $e_6$ (stroma) in the top example, and $e_3$ (tumour) with $e_4$ (normal tissue) in the bottom. These pairs show that ROAM does not simply assign high
weight to one diagnostic hotspot; it separates different tissue types through
different routed experts. Spatially separated patches selected by the same expert can share a tissue type, consistent with morphology-associated preferences emerging from ROAM's region-level routing without tissue labels.

\vspace{-1mm}
\subsection{Ablation Studies}
\vspace{-1mm}
\label{sec:ablation}
Table~\ref{tab:ablation_nsclc_uni2h} ablates ROAM on NSCLC with UNI2-h embeddings; external CPTAC AUC is the main measure, as internal AUC stays high across variants. Replacing capacity-constrained OT with softmax routing reduces external AUC from $0.855$ to $0.809$, and removing graph regularisation reduces it to $0.813$, consistent with contributions from both capacity-constrained routing and graph regularisation. Removing the routing GNN ($0.836$) or OT-guided pooling ($0.825$), or detaching the routing weights used in pooling ($0.820$, with the largest fold standard deviation of $0.055$), also lowers external AUC.
\begin{table}[t]
\centering
\caption{\textbf{Ablation study on NSCLC (LUAD vs.\ LUSC) using UNI2-h
embeddings} (mean$\pm$std over 5 folds).
Internal evaluation is on TCGA (\emph{int.}); external evaluation is on CPTAC
(\emph{ext.}).}
\vspace{-2mm}
\label{tab:ablation_nsclc_uni2h}
\setlength{\tabcolsep}{4pt}
\renewcommand{\arraystretch}{0.88}
\resizebox{\columnwidth}{!}{%
\begin{tabular}{@{}clcc@{}}
\toprule
& \textbf{Configuration} & \emph{int.} AUC$\uparrow$ & \emph{ext.} AUC$\uparrow$ \\
\midrule
\textbf{I}   & w/o routing GNN                            & 0.971$\pm$0.022 & 0.836$\pm$0.023 \\
\textbf{II}  & w/o graph regularisation                   & 0.966$\pm$0.019 & 0.813$\pm$0.035 \\
\textbf{III} & softmax routing (no capacity constraint)   & 0.964$\pm$0.029 & 0.809$\pm$0.045 \\
\textbf{IV}  & w/o OT-guided pooling (no OT modulation)    & 0.966$\pm$0.026 & 0.825$\pm$0.015 \\
\textbf{V}   & OT-guided pooling (detach routing weights)  & 0.970$\pm$0.019 & 0.820$\pm$0.055 \\
\midrule
& \textbf{ROAM (full)} & \textbf{0.976$\pm$0.015} & \textbf{0.855$\pm$0.010} \\
\bottomrule
\end{tabular}%
}
\vspace{-4mm}
\end{table}

\vspace{-1mm}
\section{Conclusion}
ROAM routes WSI region tokens to expert poolers through capacity-constrained entropic optimal transport with graph-regularised Sinkhorn updates, designed to mitigate imbalanced expert use and spatially fragmented assignment. Across four WSI benchmarks and two frozen encoders, ROAM performs strongly against MIL, MoE, and OT-based baselines, with the clearest gain in external NSCLC generalisation under UNI2-h, at lower compute than PAMoE and large transformer or graph aggregators. Ablations support both capacity-constrained routing and graph regularisation, and routed experts appear to prefer tumour, stroma, and normal tissue under slide-level supervision only. \rev{Limitations include frozen encoders, uniform expert capacities, and fixed grids that may mix tissue types within a region, motivating adaptive capacities, tissue-aware region construction, and joint encoder training.}

\vspace{-1mm}
\bibliographystyle{IEEEtran}
\bibliography{references}

\end{document}